\documentclass[journal,letterpaper]{IEEEtran}

\usepackage{silence}
\usepackage[utf8]{inputenc}
\usepackage[T1]{fontenc}
\usepackage{anyfontsize}
\usepackage{url}
\usepackage{ifthen}
\usepackage[nocompress]{cite}
\usepackage[cmex10]{amsmath}
\usepackage{balance}
\usepackage{afterpage}
\usepackage{placeins}
\usepackage{graphicx}
\usepackage{amsmath}
\usepackage{amssymb}
\usepackage{tikz}
\usepackage{amsmath}
\usepackage{float}
\usepackage{algorithm}
\usepackage{algpseudocode}
\usetikzlibrary{arrows.meta, positioning, calc}
\DeclareMathOperator*{\argmin}{arg\,min}
\DeclareMathOperator*{\quantile}{Quantile}


\usepackage[hidelinks]{hyperref}

\begin{document}
\bstctlcite{IEEEexample:BSTcontrol}

\title{Channel-State-Aware Decoder Routing Using Conformal Prediction}

\author{Omer~Levi, Alon~Amar, and Nir~Weinberger%
\thanks{The authors are with the Viterbi Faculty of Electrical and Computer Engineering, Technion -- Israel Institute of Technology, Haifa 3200003, Israel (e-mail: levi.omer@campus.technion.ac.il; aamar@technion.ac.il; nirwein@technion.ac.il).}%
\thanks{ORCID: O.~Levi, 0009-0002-7696-2655; A.~Amar, 0000-0002-4081-2359; N.~Weinberger, 0000-0001-6028-8892.}}

\maketitle

% --- abstract ---
\begin{abstract}
Wireless communication systems face a fundamental tradeoff between resources and performance at every stage of the communication link. The high data rate demands and stringent reliability requirements of 6G make this tradeoff hard to meet. Typically, the communication channel state varies over time, so a single fixed decoder, tied to a single operating point, is suboptimal in both resources and performance. Prior works target one end of this tradeoff, either high performance or low resource use, but do not adapt the performance or resources to the time-varying channel. In this paper, we propose a decoder routing method based on a lightweight classifier and a conformal prediction layer. The method selects an operating point on this tradeoff through a single, interpretable parameter, and is based on statistical guarantees. We exemplify its use for decoding of low-density parity-check codes, though it is generally applicable to other stages of the communication link that raise the same tradeoff. We show that our proposed router maintains the user-requested operating point across varied scenarios, and under time-varying channels. We also show that the guarantee is empirically preserved even when some of the channel assumptions are relaxed.
\end{abstract}

% --------------------
% --- Introduction ---
% --------------------
\section{Introduction}
\label{sec:intro}

The design of physical-layer communication involves selecting a point on the tradeoff between performance and resource consumption. Typically, the channel varies over time, and statically setting a fixed operating point is not efficient, because a system should allocate few resources when the channel is degraded, and increase resource use only when a reliable channel makes the extra performance worth the additional cost. Over the past decade, deep learning (DL) has advanced physical-layer communication, often improving performance and reliability at the cost of greater resource consumption~\cite{Deep_Comm_Survey,Deep_Receivers_Survey}. Such models rarely fit next-generation standards such as 6G, ultra-reliable low-latency communication (URLLC), and large-scale Internet-of-Things (IoT), which impose strict latency, energy, and computation budgets under stringent reliability~\cite{20_6G_questions,res_aloc_survey,URLLC_tutorial}. This further emphasizes the importance of an adequate balance between performance and resources. As a motivating example, in this paper, we study this tradeoff in decoding over wireless channels, where low-density parity-check (LDPC) codes are a popular choice. Belief-propagation (BP) offers low, predictable cost~\cite{BP_generalizations,BP_OG,LDPC,LDPC_shannon}, while its graph-neural-network (GNN) counterpart~\cite{nvidia_gnn_bp} improves performance on reliable channels~\cite{BP_ML} at high computational cost.

The same balance between computation and performance appears in several lines of work that combine or choose among models. Mixture-of-experts activates a fixed number of experts for every input, regardless of its difficulty, which can waste computation on easy inputs~\cite{Jacobs1991Adaptive,Shazeer2017Outrageously}. Learning-to-defer adapts to each input, but may pay for both the model and the downstream decision-maker, and adjusting its compute budget can require retraining~\cite{Madras2018Predict,Mozannar2020Consistent}. Early exit instead adapts a single model's computation to whatever each input warrants~\cite{CALM}. \textit{Conformal prediction} (CP)~\cite{CP_OG} adds a distribution-free statistical guarantee, applied in communication~\cite{CP_Comm_survey}. None of these methods, however, routes among decoders under CP's guarantee. GNNs, which are of high computational cost, are already used for both decoding~\cite{nvidia_gnn_bp} and other receiver tasks, such as equalization and channel tracking~\cite{gnn_equalization,gnn_channel_tracking}.

This tension motivates the design of a \textit{channel-state-aware} receiver that adapts its decoding pipeline in real time to the observed channel conditions, rather than committing to a single decoder. Each channel output, typically a single codeword, is routed to one of $N$ candidate decoders. Each decoder occupies a distinct operating point between performance, which we quantify by the error rate in this work, and resources such as energy, compute, and latency. A natural approach to this routing problem trains a channel-state classifier that identifies the channel conditions from the received block and chooses the matching decoder. We begin our experiments with the simplest case, a pool of two decoders (\mbox{$N=2$}) that routes between the BP decoder and the GNN decoder. When the channel is degraded, the classifier chooses the BP decoder, since both decoders then perform similarly and the BP decoder suffices. When the channel is reliable, the classifier chooses the GNN decoder, since its performance gain justifies the added resources~\cite{nvidia_gnn_bp,Deep_Receivers_Survey}.

The gap in this approach is that classifier confidence is \textit{uncalibrated}, since classifiers often produce high-confidence predictions even when wrong, particularly under distribution shift~\cite{CP_uncalibrated_Cls,CP_uncalibrated_NN_img_Cls,CP_uncalibrated_NN_img_Cls_2}. Such shift is common in communication, where deployment conditions differ from those seen during training, for example through noise correlation, fading, or hardware impairments. This miscalibration raises two needs a plain classifier does not meet. The first is a way to refrain from committing when a prediction is unreliable. The second is interpretable control over the operating point, which a classifier alone does not provide, since it returns only a decision.

In this work, we address this gap by wrapping the channel-state classifier in a CP layer, which replaces raw classifier confidence with a distribution-free, per-class coverage guarantee~\cite{CP_OG,CP_book}. The receiver can then separate confident predictions from uncertain ones, and refrain when a prediction is unreliable. This guarantee carries a single interpretable parameter, \textit{the miscoverage level} $\alpha$, which the user sets to select the operating point on the performance-resource tradeoff. On this basis, we propose \textit{conformal decoder routing}, which routes the channel output to a decoder based on a calibrated prediction set. To measure how reliably the routing respects this tradeoff, we introduce the notion of \textit{protection rate}, the probability that a block is routed to a decoder that meets the performance target or the resource budget of its true channel state, and we show that $\alpha$ lower-bounds it. The method operates \textit{blindly}, since the classifier features come directly from the log-likelihood ratios (LLRs) at the channel output, so the receiver needs no channel estimation or prior channel-state information.

We validate the framework end-to-end in three settings: four \mbox{$N=2$} impairment scenarios with distinct LLR statistics, an \mbox{$N=4$} decoder pool, and a large-scale coded orthogonal frequency-division multiplexing (OFDM) receiver over 3GPP tapped-delay-line (TDL) fading. The method is robust across these settings: $\alpha$ controls the operating point, CP captures the classifier's mistakes, and the protection rate reaches its $1-\alpha$ target. Per-class coverage is largely maintained, even under a distribution shift.

We summarize our contributions as follows.
\begin{itemize}
  \item We propose conformal decoder routing among multiple decoders to control the performance-resource tradeoff, and we introduce the protection rate, a notion of confidence tailored to the user's needs in this routing problem.
  \item We design a blind channel-state classifier that acts on a summary of the channel-output LLRs, with no channel estimation or prior channel-state information.
  \item We show that the router is robust across varied impairment scenarios, decoder-pool sizes, and a large-scale OFDM system.
\end{itemize}

% ------------------------------------
% --- Background and Preliminaries ---
% ------------------------------------
\section{Background and Preliminaries}
\label{sec:background_and_preliminaries}

\subsection{Communication Model}
\label{subsec:system_model}
We consider a block-coded communication system~\cite{proakis2001digital}. In every block, $k$ information bits $\mathbf{b}\in\{0,1\}^{k}$ are encoded into a codeword of $n$ bits and mapped to a vector of quadrature phase-shift keying (QPSK) symbols $\mathbf{x}$. The symbols pass through a channel and are received as
\begin{equation}
    \mathbf{y} = \mathbf{H}\circledast\mathbf{x} + \mathbf{w},
    \label{eq:general_channel}
\end{equation}
where $\mathbf{H}$ is the channel response, $\circledast$ denotes convolution, and $\mathbf{w}$ is additive noise. This paper isolates the challenges of the decoding stage, so estimating and equalizing $\mathbf{H}$ belongs to an earlier stage that we treat as ideally solved.

\begin{figure}[t]
    \centering
    \resizebox{\columnwidth}{!}{% block_diagram_top.tex — top panel split out of block_diagram_v2: full communication system.
% Original combined figure kept pristine in block_diagram_v2.tex. Include with \input{block_diagram_top}.
\begin{tikzpicture}[
    node distance = 1.0cm,
    every node/.style = {font=\Large},
    tblock/.style = {draw, rectangle, minimum width=1.7cm, minimum height=1.25cm, font=\LARGE},
    tcirc/.style  = {draw, circle,    minimum size=1.25cm, inner sep=1pt, font=\LARGE},
    sumc/.style   = {draw, circle,    minimum size=0.75cm, inner sep=0pt, font=\LARGE},
    arr/.style    = {-{Latex[length=2.6mm]}, thick},
    lab/.style    = {font=\LARGE},
]
    \node[tcirc]                                                     (sb)    {$\mathbf{b}$};
    \node[tblock, right=0.85cm of sb]                                (enc)   {Enc.};
    \node[tblock, right=0.85cm of enc]                               (map)   {Map.};
    \node[tblock, right=0.85cm of map]                               (ch)    {$\mathbf{H}$};
    \node[sumc,   right=0.85cm of ch]                                (sum)   {$+$};
    \node[tblock, right=0.85cm of sum]                               (dmap)  {Demap.};
    \node[tblock, right=0.85cm of dmap, dashed]                      (adec)  {Dec.};
    \node[tcirc,  right=0.85cm of adec]                              (sbhat) {$\hat{\mathbf{b}}$};

    \node[lab, above=0.95cm of sum]                                  (wsrc)  {$\mathbf{w}$};

    \draw[arr] (sb)    -- (enc);
    \draw[arr] (enc)   -- (map);
    \draw[arr] (map)   -- node[above, lab]{$\mathbf{x}$}  (ch);
    \draw[arr] (ch)    -- (sum);
    \draw[arr] (wsrc)  -- (sum);
    \draw[arr] (sum)   -- node[above, lab]{$\mathbf{y}$}  (dmap);
    \draw[arr] (dmap)  -- node[above, lab]{$\mathbf{L}$}  (adec);
    \draw[arr] (adec)  -- (sbhat);
\end{tikzpicture}}
    \caption{Full communication system. Information bits $\mathbf{b}$ are encoded, QPSK-mapped to $\mathbf{x}$, transmitted through a channel with response $\mathbf{H}$ and additive noise $\mathbf{w}$ as in~\eqref{eq:general_channel}, and soft-demapped to an LLR vector $\mathbf{L}$. The dashed block is our proposed channel-state-aware decoder, detailed in Section~\ref{sec:method} and Fig.~\ref{fig:block_diagram_bottom}.}
    \label{fig:block_diagram_top}
\end{figure}
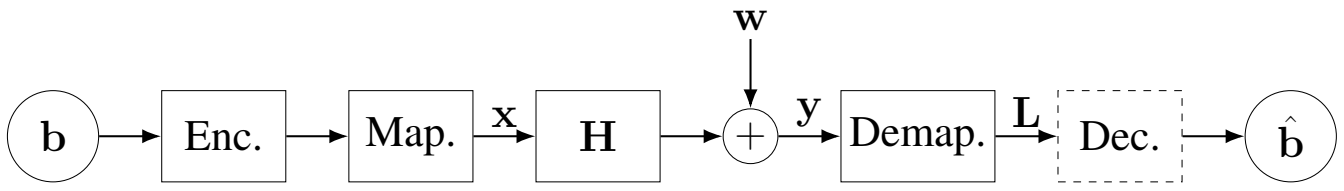

At the receiver, a soft demapper produces an LLR vector $\mathbf{L}\in\mathbb{R}^{n}$, whose $\ell$th entry $L_\ell$ is the LLR of the $\ell$th coded bit. The transmitter chain and demapping rule are standard and illustrated in \mbox{Fig.~\ref{fig:block_diagram_top}}. The demapper is fixed and computes LLRs under a memoryless $\mathcal{CN}(0,N_0)$ assumption. This is exact for AWGN, but a deliberate mismatch for the other channels described next.

\subsection{Channel, Noise and Impairment Models}
\label{subsec:noise_models}
A channel realization is governed by a parameter vector $\boldsymbol{\theta}$ that varies from block to block and is never observed by the receiver. It always includes the signal-to-noise ratio $E_b/N_0$ (energy per bit to noise power spectral density), and additional impairments are set by their own parameters. We next describe three channel models, followed by three additive noise distributions, where any noise distribution combines with any channel impairment.

\noindent\textbf{Additive white Gaussian noise (AWGN).}\enspace The baseline channel adds memoryless Gaussian noise with noise vector \mbox{$\mathbf{w} \sim \mathcal{CN}(\mathbf{0}, N_0\mathbf{I})$}. Here \mbox{$\boldsymbol{\theta}$} contains just \mbox{$(E_b/N_0)$}.

\noindent\textbf{Colored noise (AR($1$)).}\enspace Colored Gaussian noise generalizes AWGN to temporally correlated samples whose entries follow a first-order autoregressive model
\begin{equation}
    w_r = \rho\, w_{r-1} + \sqrt{1-\rho^{2}}\, e_r, \qquad e_r \sim \mathcal{CN}(0, N_0)\ \text{i.i.d.},
    \label{eq:ar1}
\end{equation}
with correlation coefficient \mbox{$\rho\in[0,1)$}, where the index \mbox{$r$} runs over the channel uses in a block, so \mbox{$w_r$} and \mbox{$w_{r-1}$} are the noise samples on consecutive symbols. Setting \mbox{$\rho=0$} recovers AWGN. Here \mbox{$\boldsymbol{\theta}$} contains \mbox{$(E_b/N_0,\, \rho)$}. This models time-correlated noise, such as filtered or partial-band interference.

\noindent\textbf{Bernoulli-Gaussian (BG).}\enspace Impulsive noise, where each entry \mbox{$w_\ell$} of \mbox{$\mathbf{w}$} is drawn i.i.d., with a Bernoulli indicator \mbox{$b_\ell\sim\mathrm{Bernoulli}(p)$} selecting a background term (\mbox{$b_\ell=0$}) or a rare high-power impulse (\mbox{$b_\ell=1$}),
\begin{equation}
    w_\ell \mid b_\ell \sim \mathcal{CN}\!\big(0,\ (1-b_\ell)\,N_0 + b_\ell\,\kappa N_0\big), \quad \kappa \gg 1,
    \label{eq:bg}
\end{equation}
with impulse rate $p$. Here $p$ is added to the parameter set $\boldsymbol{\theta}$, alongside $E_b/N_0$ and $\kappa$. Such impulses arise from sources like switching transients or man-made interference.

\noindent\textbf{Quantization.}\enspace Each in-phase and quadrature sample is passed through a uniform scalar analog-to-digital converter (ADC) with fixed $q$-bit resolution and clipping range $\pm c$, placed before the demapper at the receiver front end. The clipping level $c$ is state dependent, modeling an automatic gain control (AGC) whose input range is mis-set under a degraded channel so more samples overload, while the resolution $q$ is held fixed. Finite-resolution ADCs and AGC-driven clipping are well-studied receiver front-end effects~\cite{Mo2016Hybrid, Jacobsson2016Throughput}. Both $q$ and $c$ are added to $\boldsymbol{\theta}$.

\noindent\textbf{LLR mismatch.}\enspace After demapping, the receiver scales each LLR by an independent random factor,
\begin{equation}
    \tilde{L}_\ell = L_\ell\,(1 + \xi_\ell), \qquad \xi_\ell \sim \mathcal{N}(0,\, \sigma_\xi^{2}),
    \label{eq:llr_mismatch_alt}
\end{equation}
where the standard deviation $\sigma_\xi$ controls the mismatch strength. The multiplicative form is motivated by how an LLR depends on the assumed noise power. Under the Gaussian model the LLR is inversely proportional to the assumed noise power, since $L_\ell = 2\,\mathrm{Re}(\cdot)/N_0$, and a receiver works with an estimate $\hat{N}_0$ rather than the true $N_0$. Writing $\hat{N}_0 = N_0/(1+\xi_\ell)$ scales the LLR by $(1+\xi_\ell)$, which recovers~\eqref{eq:llr_mismatch_alt}, so each bit is decoded with a slightly wrong noise-power estimate, equivalently a per-bit SNR error. We use this as a standard mismatched-decoding abstraction~\cite{Yazdani2009Linear, VanDijk2003Correcting} for decoding under imperfect noise-power or channel-parameter knowledge, as can arise in blind receivers with short pilot fields or fast fading. The mismatch is state dependent, with $\sigma_\xi$ larger in the less reliable state. When this addition is applied, $\sigma_\xi$ is added to the parameter vector $\boldsymbol{\theta}$.

\noindent\textbf{Co-channel interference (CCI).}\enspace In the degraded state, an independent interferer is summed onto the received samples before demapping,
\begin{equation}
    \mathbf{y} = \mathbf{x} + \mathbf{w} + \beta\,\mathbf{s}, \qquad \mathbf{s} = \mathbf{x}_{\mathrm{int}} + \mathbf{e}_{\mathrm{int}},
    \label{eq:cci}
\end{equation}
where $\mathbf{x}_{\mathrm{int}}$ is an independent modulated block from another user, $\mathbf{e}_{\mathrm{int}}\sim\mathcal{CN}(\mathbf{0}, N_0\mathbf{I})$ a light Gaussian term, and $\beta$ the interferer power scale. The interferer is structured and non-Gaussian, present only in the degraded state, and $\beta$ is added to the parameter set $\boldsymbol{\theta}$.

\subsection{A Brief Overview of Conformal Prediction}
\label{subsec:cp_overview}
CP~\cite{CP_OG, CP_book,CP_data_survey} is a general framework for uncertainty quantification. More recently, it has been adapted to deep-learning models. Using a held-out calibration set, it transforms the output of a trained model into a prediction set that contains the true label with a finite-sample, user-specified coverage guarantee. Its appeal stems from three properties: First, it is distribution-free, requiring no assumptions on the data beyond exchangeability of the calibration and test data blocks, meaning that their joint distribution is invariant to reordering (a condition strictly weaker than being i.i.d.). Second, it is model-agnostic, wrapping any existing classifier without need for retraining. Third, it exposes to the user a single, interpretable parameter, which directly controls the confidence level of every decision. These properties have driven the adoption of conformal prediction across various domains, including image classification~\cite{CP_many_classes}, language-model generation~\cite{CALM,CP_LLM}, and natural language processing~\cite{CP_NLP_survey}, as well as machine learning broadly~\cite{CP_ML} and, specifically, communications systems~\cite{CP_Comm_survey}.

We next briefly describe the CP mechanism. Calibration uses a labeled hold-out set of $M$ blocks $\mathcal{S}_{\mathrm{cal}}=\{(\boldsymbol{\lambda}^{(m)},\,i^{*(m)})\}_{m=1}^{M}$, disjoint from the data used to train the classifier, so the calibration scores stay independent of the fitted model. Here $\boldsymbol{\lambda}^{(m)}\in\mathbb{R}^{d}$ is the feature vector and $i^{*(m)}\in\mathcal{C}$ the ground-truth class of the $m$th calibration block, where $\mathcal{C}$ is the set of channel classes. A nonconformity score $s_i:\mathbb{R}^{d}\to\mathbb{R}$, one for each class $i\in\mathcal{C}$, measures how atypical the feature vector $\boldsymbol{\lambda}$ is for class $i$ relative to the calibration distribution. From the calibration scores $s^{(m)}=s_{i^{*(m)}}(\boldsymbol{\lambda}^{(m)})$, $m=1,\dots,M$, we take the empirical $(1-\alpha)$-quantile $\hat{q}_{\alpha}=\quantile(\{s^{(m)}\}_{m=1}^{M},\,1-\alpha)$, where $\alpha\in(0,1)$ is the user-specified miscoverage level. In finite samples this quantile is the $\lceil (M+1)(1-\alpha)\rceil$-th smallest calibration score. At test time, a feature vector $\boldsymbol{\lambda}$ yields the prediction set, i.e., the classes whose nonconformity scores are sufficiently small:
\[
    \mathcal{C}_\alpha(\boldsymbol{\lambda})=\{i\in\mathcal{C}:s_i(\boldsymbol{\lambda})\le\hat{q}_{\alpha}\}.
\]
This set satisfies the marginal coverage guarantee $\Pr(i^{*}\in\mathcal{C}_\alpha(\boldsymbol{\lambda}))\ge1-\alpha$, where $i^{*}\in\mathcal{C}$ is the ground-truth class. Increasing $\alpha$ lowers the coverage target $1-\alpha$ and shrinks the quantile $\hat{q}_{\alpha}$, thus contracting the prediction sets toward singletons, while decreasing $\alpha$ enlarges them. Thus, $\alpha$ is a single parameter that controls the prediction-set size. This tradeoff is explicit and requires no retraining. The calibration process runs offline, and at test time CP adds only $|\mathcal{C}|$ scalar score evaluations per block on top of the classifier, which is a negligible cost.

The framework can be further extended to \textit{Mondrian CP}~\cite{CP_book, vovk2003mondrian, CP_many_classes}, which partitions the calibration set by class and computes a separate quantile for each class $i\in\mathcal{C}$, as
\[
  \hat{q}_{\alpha,i}=\quantile(\{s^{(m)}:i^{*(m)}=i\}_{m=1}^{M},\,1-\alpha),
\]
yielding the class-conditional prediction set
\begin{equation}
  \mathcal{C}_\alpha(\boldsymbol{\lambda}) :=
  \left\{ i \in \mathcal{C} :
    s_i(\boldsymbol{\lambda}) \leq \hat{q}_{\alpha,i}
  \right\}.
  \label{eq:mondrian_set}
\end{equation}
From a theoretical perspective, this strengthens the marginal coverage guarantee to a class-conditional one, that is,
\begin{equation}
  \min_{i\in\mathcal{C}}\Pr\!\left( i^{*} \in \mathcal{C}_\alpha(\boldsymbol{\lambda}) \mid i^{*} = i \right)
  \geq 1 - \alpha.
  \label{eq:mondrian_coverage}
\end{equation}

\section{Conformal Decoder Routing}
\label{sec:method}

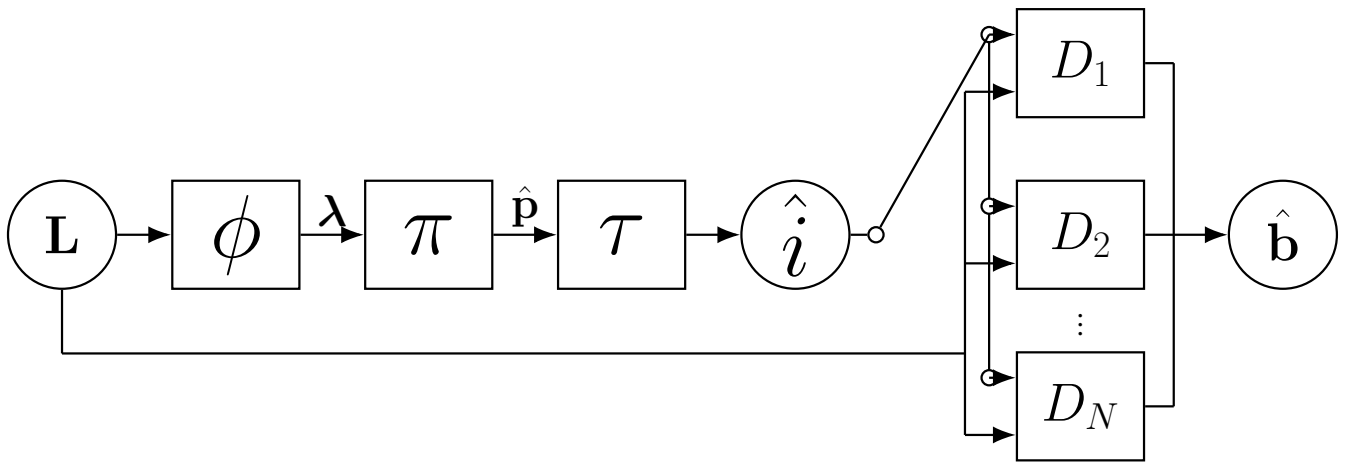
\begin{figure}[t]
    \centering
    \resizebox{\columnwidth}{!}{% block_diagram_bottom_big.tex — CANDIDATE enlarged variant of block_diagram_bottom.
% Bigger boxes/circles, thicker lines, larger fonts, shorter lead-in to bhat and
% shorter lead-out of ihat, more vertical spread so it scales up at \columnwidth.
% Not referenced by the paper until approved.
\begin{tikzpicture}[
    node distance = 1.0cm,
    every node/.style = {font=\Large},
    block/.style  = {draw, line width=1pt, rectangle, minimum width=2.0cm, minimum height=1.7cm, font=\Huge},
    circ/.style   = {draw, line width=1pt, circle,    minimum size=1.7cm, inner sep=1pt, font=\Huge},
    arr/.style    = {-{Latex[length=3.6mm]}, line width=1pt},
    lab/.style    = {font=\huge},
]
%% ── Main chain: L -> phi -> pi -> tau -> i ──────────────────────────────────
\node[circ]                           (Lin)    {$\mathbf{L}$};
\node[block, right=0.85cm of Lin, font=\fontsize{40}{46}\selectfont]     (phi)    {$\phi$};
\node[block, right=1.0cm of phi, font=\fontsize{40}{46}\selectfont]      (pi_cls) {$\pi$};
\node[block, right=1.0cm of pi_cls, font=\fontsize{40}{46}\selectfont]   (tau)    {$\tau$};
\node[circ,  right=0.85cm of tau, font=\fontsize{40}{46}\selectfont]     (iout)   {$\hat{i}$};

\draw[arr] (Lin) -- (phi);
\draw[arr] (phi)    -- node[above, lab]{$\boldsymbol{\lambda}$} (pi_cls);
\draw[arr] (pi_cls) -- node[above, lab]{$\hat{\mathbf{p}}$}    (tau);
\draw[arr] (tau)    -- (iout);

%% ── Decoder nodes (shorter lead-out of i, taller spread) ────────────────────
\node[block, right=2.6cm of iout, yshift= 2.7cm]  (D1) {$D_1$};
\node[block, right=2.6cm of iout, yshift= 0.0cm]  (D2) {$D_2$};
\node[block, right=2.6cm of iout, yshift=-2.7cm]  (DN) {$D_N$};

%% ── Output node (shorter lead-in to bhat) ───────────────────────────────────
\node[circ, right=1.3cm of D2]  (bhat) {$\hat{\mathbf{b}}$};

%% ── Vertical dots between D2 and DN ────────────────────────────────────────
\node[yshift=0.04cm] at ($(D2.south)!0.5!(DN.north)$) {$\vdots$};

%% ── i -> switch terminal ──────────────────────────────────────────────────
\coordinate (piOut) at ($(iout.east)+(0.4cm,0)$);
\node[draw, line width=1pt, circle, fill=white, inner sep=2.4pt] (piTerm) at (piOut) {};
\draw[line width=1pt] (iout.east) -- (piTerm);

%% ── Two separate input buses (L bus to decoders, switch bus) ───────────────
\def\offset{0.45}
\coordinate (LBusX)   at ($(D1.west)+(-0.80cm, 0)$);
\coordinate (piBusX)  at ($(D1.west)+(-0.42cm, 0)$);

\coordinate (LTapTop) at ($(LBusX  |- D1.west)+(0,-\offset cm)$);
\coordinate (LTapMid) at ($(LBusX  |- D2.west)+(0,-\offset cm)$);
\coordinate (LTapBot) at ($(LBusX  |- DN.west)+(0,-\offset cm)$);

\coordinate (piTapTop) at ($(piBusX |- D1.west)+(0,+\offset cm)$);
\coordinate (piTapMid) at ($(piBusX |- D2.west)+(0,+\offset cm)$);
\coordinate (piTapBot) at ($(piBusX |- DN.west)+(0,+\offset cm)$);

%% L fork from input circle, drop, run right to bus, vertical bus
\coordinate (forkDrop) at ($(Lin.south)+(0,-1.0cm)$);
\draw[line width=1pt] (Lin.south) -- (forkDrop);
\draw[line width=1pt] (forkDrop)  -- (forkDrop -| LBusX);
\draw[line width=1pt] (LTapTop)   -- (LTapBot);

\foreach \D/\tap in {D1/LTapTop, D2/LTapMid, DN/LTapBot}{
    \draw[arr] (\tap) -- (\tap -| \D.west);
}

%% switch bus
\draw[line width=1pt] (piTapTop) -- (piTapBot);
\foreach \tap in {piTapTop, piTapMid, piTapBot}{
    \node[draw, line width=1pt, circle, fill=white, inner sep=2.4pt] at (\tap) {};
}
\foreach \D/\tap in {D1/piTapTop, D2/piTapMid, DN/piTapBot}{
    \draw[arr] (\tap) -- (\tap -| \D.west);
}
\draw[line width=1pt] (piTerm) -- (piTapTop);

%% ── Output bus ─────────────────────────────────────────────────────────────
\coordinate (outX)   at ($(D1.east)+(0.45cm, 0)$);
\coordinate (outTop) at (outX |- D1.east);
\coordinate (outMid) at (outX |- D2.east);
\coordinate (outBot) at (outX |- DN.east);

\draw[line width=1pt] (D1.east) -- (outTop);
\draw[line width=1pt] (D2.east) -- (outMid);
\draw[line width=1pt] (DN.east) -- (outBot);
\draw[line width=1pt] (outTop)  -- (outBot);
\draw[arr]   (outMid)  -- (bhat.west);
\end{tikzpicture}}
    \caption{Channel-state-aware decoder detail. $\mathbf{L}$ is fed to a feature extractor $\phi$ and to the decoder pool in parallel. The feature vector $\boldsymbol{\lambda}=\phi(\mathbf{L})$ is scored by classifier $\pi$ into $\hat{\mathbf{p}}$. The CP routing policy block $\tau$ converts $\hat{\mathbf{p}}$ to a decoder index $\hat{i}\in[N]$. The selected decoder $D_{\hat{i}}$ produces the bit estimate $\hat{\mathbf{b}}$.}
    \label{fig:block_diagram_bottom}
\end{figure}

The conformal prediction layer of Section~\ref{subsec:cp_overview} outputs a prediction set $\mathcal{C}_\alpha(\boldsymbol{\lambda})$ that may contain several channel states. Conformal decoder routing turns that set into a single decoder choice for each received block, through a classifier followed by a routing policy. Its full flow, discussed throughout this section, is shown in \mbox{Fig.~\ref{fig:block_diagram_bottom}}.

\subsection{Decoder Pool and Routing Principle}
The receiver is equipped with a fixed pool of $N$ decoders $\{D_1,\dots,D_N\}$. Each decoder $D_i$ maps $\mathbf{L}$ to a hard bit estimate $\hat{\mathbf{b}}\in\{0,1\}^{k}$ and carries two costs: a performance cost $P_i$, its bit error rate (BER), and a resource cost $R_i$, which may aggregate computation, latency, and energy. Higher-capability decoders typically attain lower BER at greater cost, which induces a tradeoff between $P_i$ and $R_i$ across the pool. Rather than committing statically to one decoder, the receiver selects a decoder for each block. The optimal choice depends on the unknown channel parameters $\boldsymbol{\theta}$.

The feature vector $\boldsymbol{\lambda}$ is a low-dimensional summary extracted from the LLRs by a feature map $\phi$,
\begin{equation}
    \boldsymbol{\lambda} = \phi(\mathbf{L}) \in \mathbb{R}^{d},
    \label{eq:feature_extractor}
\end{equation}
which summarizes the statistics of $\mathbf{L}$, with \mbox{$d$} the number of extracted features. The feature map $\phi$ operates blindly, with no channel estimation or state information. We specify its form in Section~\ref{sec:Experiments_and_Results}, with the experimental setup.

A classifier $\pi$ infers the channel state from $\boldsymbol{\lambda}$, and a CP routing policy $\tau$ converts that soft estimate into a calibrated decoder index
\begin{equation}
    \hat{i} = \tau\!\bigl(\pi(\boldsymbol{\lambda})\bigr) \in [N] := \{1,\dots,N\}.
    \label{eq:policy}
\end{equation}

For each received block, the method executes the four steps summarized in Algorithm~\ref{alg:cp-routing}: classify, predict the conformal set, route, and decode. The channel is sampled once per block, and all four steps operate on the same block, its LLR vector $\mathbf{L}$ and the features $\boldsymbol{\lambda}=\phi(\mathbf{L})$ derived from it.

\subsection{Classifier}
A classifier $\pi$ is trained on the feature vector $\boldsymbol{\lambda}=\phi(\mathbf{L})$ of~\eqref{eq:feature_extractor}. It maps $\boldsymbol{\lambda}$ to a score vector on the probability simplex over the class set $\mathcal{C}$,
\begin{equation}
    \hat{\mathbf{p}}(\boldsymbol{\lambda})
    = \pi(\boldsymbol{\lambda})
    = \bigl[\hat{p}_1(\boldsymbol{\lambda}),\, \dots,\, \hat{p}_{|\mathcal{C}|}(\boldsymbol{\lambda})\bigr],
    \quad \sum_{i\in\mathcal{C}} \hat{p}_i(\boldsymbol{\lambda}) = 1,
    \label{eq:classifier_output}
\end{equation}
where $\hat{p}_i$ is the estimated probability that the block is in channel state $i$. We detail the feature map $\phi$ and the classifier design $\pi$ in Section~\ref{sec:Experiments_and_Results}.

\subsection{Conformal Prediction Wrapper}
The classifier output~\eqref{eq:classifier_output} is passed to the Mondrian CP of Section~\ref{subsec:cp_overview}. Because routing needs the coverage guarantee to hold within each class, we calibrate a separate quantile $\hat{q}_{\alpha,i}$ per channel class rather than the pooled quantile of marginal CP. These quantiles apply to the nonconformity score
\begin{equation}
    s_i(\boldsymbol{\lambda}) = 1 - \hat{p}_i(\boldsymbol{\lambda}), \qquad i\in\mathcal{C},
    \label{eq:score}
\end{equation}
which is large when the classifier judges channel state $i$ as unlikely for the block. By design, the prediction set~\eqref{eq:mondrian_set} assures the class-conditional guarantee~\eqref{eq:mondrian_coverage}.

\subsection{Policy-Driven Routing}
\label{subsec:policy}
The prediction set $\mathcal{C}_\alpha(\boldsymbol{\lambda})$ does not necessarily prescribe a unique decoder. Because its elements are channel states rather than decoders, the pool size need not match the number of states, as in the OFDM experiment where two decoders serve three channel states. The routing policy $\tau$ of~\eqref{eq:policy} maps $\mathcal{C}_\alpha(\boldsymbol{\lambda})$ to a decoder index through one of two operating modes, applied when $\lvert\mathcal{C}_\alpha(\boldsymbol{\lambda})\rvert > 1$:
\begin{itemize}
    \item \textbf{Protect-performance:} select the decoder with the lowest error rate,
          $\hat{i} = \argmin_{i \in \mathcal{C}_\alpha(\boldsymbol{\lambda})}\, P_i$.
    \item \textbf{Protect-resources:} select the most resource-efficient decoder,
          $\hat{i} = \argmin_{i \in \mathcal{C}_\alpha(\boldsymbol{\lambda})}\, R_i$.
\end{itemize}
When $\lvert\mathcal{C}_\alpha(\boldsymbol{\lambda})\rvert = 1$, both modes follow the singleton directly. The operating mode is a design decision fixed before deployment, where $\alpha$ serves as a fine-tuner that governs the size of $\mathcal{C}_\alpha(\boldsymbol{\lambda})$, and by extension, how often the mode must act.

The notion of protection is specific to each mode. Under protect-performance, a block is protected when routed to a decoder whose error rate is no higher than the channel warrants, i.e., $P_{\hat{i}} \leq P_{i^*}$. Under protect-resources, a block is protected when the chosen decoder uses no more resources than the channel requires, i.e., $R_{\hat{i}} \leq R_{i^*}$. The corresponding protection rates are
\begin{equation}
    \rho_{P} \;\triangleq\; \Pr\bigl(P_{\hat{i}} \leq P_{i^{*}}\bigr),
    \qquad
    \rho_{R} \;\triangleq\; \Pr\bigl(R_{\hat{i}} \leq R_{i^{*}}\bigr).
    \label{eq:protection_rates}
\end{equation}
Applying the guarantee~\eqref{eq:mondrian_coverage} to~\eqref{eq:protection_rates} immediately yields
\begin{equation}
    \rho_{P} \;\geq\; 1-\alpha, \qquad \rho_{R} \;\geq\; 1-\alpha,
    \label{eq:protection_bound}
\end{equation}
so \mbox{$1-\alpha$} lower-bounds the protection rate under either mode.

\begin{algorithm}[H]
\caption{Conformal Decoder Routing}
\label{alg:cp-routing}
\textbf{Input:} received LLR vector $\mathbf{L}$, decoder pool $\{D_i\}_{i=1}^{N}$, miscoverage level $\alpha \in (0,1)$, routing policy, precomputed Mondrian quantiles $\{\hat{q}_{\alpha,i}\}_{i\in\mathcal{C}}$

\textbf{Output:} estimated information bits $\hat{\mathbf{b}}$
\begin{enumerate}
    \item $\boldsymbol{\lambda} \gets \phi(\mathbf{L})$ \hfill \textit{// feature extraction}
    \item $\hat{\mathbf{p}} \gets \pi(\boldsymbol{\lambda})$ \hfill \textit{// classification}
    \item \textbf{for} each $i \in \mathcal{C}$ \textbf{do}
    \item \quad $s_i \gets 1 - \hat{p}_i$ \hfill \textit{// nonconformity scores}
    \item \textbf{end for}
    \item $\mathcal{C}_\alpha(\boldsymbol{\lambda}) \gets \{\, i \in \mathcal{C} : s_i \leq \hat{q}_{\alpha,i} \,\}$ \hfill \textit{// prediction set}
    \item \textbf{if} $\lvert\mathcal{C}_\alpha(\boldsymbol{\lambda})\rvert = 1$ \textbf{then}
    \item \quad $\hat{i} \gets$ the single element of $\mathcal{C}_\alpha(\boldsymbol{\lambda})$
    \item \textbf{else if} protect-performance \textbf{then}
    \item \quad $\hat{i} \gets \argmin_{i \in \mathcal{C}_\alpha(\boldsymbol{\lambda})} P_i$
    \item \textbf{else} \hfill \textit{// protect-resources}
    \item \quad $\hat{i} \gets \argmin_{i \in \mathcal{C}_\alpha(\boldsymbol{\lambda})} R_i$
    \item \textbf{end if}
    \item $\hat{\mathbf{b}} \gets D_{\hat{i}}(\mathbf{L})$ \hfill \textit{// decoding}
\end{enumerate}
\end{algorithm}

% -------------------------------
% --- Experiments and Results ---
% -------------------------------
\section{Single-Carrier Experiments}
\label{sec:Experiments_and_Results}

In this section, we demonstrate our method of Section~\ref{sec:method} across five experiments: four impairment scenarios with \mbox{$N=2$} decoders spanning qualitatively different LLR statistics (Sections~\ref{subsec:agg_results}--\ref{subsec:cp_value}), and a generalization to \mbox{$N=4$} decoders (Section~\ref{subsec:4state}). The aim of this section is to both quantify the gains of the method we propose as well as to characterize the actual contribution of CP to that gain. These experiments form a controlled environment, where each impairment is injected in isolation in a block-i.i.d.\ manner, so the behavior of the proposed mechanism can be probed one effect at a time. This is in contrast to the large-scale coded-OFDM experiment of Section~\ref{sec:ofdm}, which embeds the framework in a full standardized-fading receiver with temporal memory.

\subsection{Experimental Setup}
\label{subsec:setup}

All experiments in this section build on the system model of Section~\mbox{\ref{subsec:system_model}}, shaping its components into end-to-end tests of the routing framework. As established there, the single-carrier setting sets \mbox{$\mathbf{H}=\mathbf{I}$}, the channel response of~\mbox{\eqref{eq:general_channel}}, which models full channel state information (CSI), and each impairment acts on this base channel. The framework is general, and conformal decoder routing could serve many communication problems, opening a broad space for future experiments beyond those studied here. We therefore begin with \mbox{$N=2$} decoders and extend to \mbox{$N=4$} in Section~\mbox{\ref{subsec:4state}}.

\subsubsection{Decoder pool}
We instantiate \mbox{$N=2$} decoders for an LDPC code. The code has \mbox{$(n,k)=(63,45)$} (rate \mbox{$5/7$}, \mbox{$18$} parity checks). $D_1$ is a standard BP decoder with $T_{\mathrm{BP}}=10$ iterations~\cite{Factor_Graphs}, denoted BP-10, and $D_2$ is the GNN decoder of~\cite{nvidia_gnn_bp} with $T_{\mathrm{GNN}}=8$ message-passing iterations, denoted GNN-8, which replaces BP's fixed message update rules with learned functions on the same Tanner graph~\cite{tanner1981}, in a model-based deep-learning fashion~\cite{Model_Based}. Both share the interface $\mathbf{L}\mapsto\hat{\mathbf{b}}$ and differ only in their internal computation and in the resulting $(P_i,R_i)$ profile shown later in Table~\ref{tab:results}. The \mbox{$N=4$} experiment of Section~\ref{subsec:4state} reuses this GNN-8 and BP-10 and adds two lighter BP decoders with $T_{\mathrm{BP}}=8$ and $3$ iterations, BP-8 and BP-3, extending the pool toward computationally lighter options.
\subsubsection{Classifier and feature map}
\label{subsubsec:classifier_impl}
The classifier $\pi$ is a lightweight logistic regression model that maps the feature vector $\boldsymbol{\lambda}$ defined in~\eqref{eq:feature_extractor} to the score vector $\hat{\mathbf{p}}(\boldsymbol{\lambda})$ of~\eqref{eq:classifier_output}. The feature map $\phi$ is computed blindly from the LLR vector $\mathbf{L}$. Let $\bar{L}$ and $\sigma_{L}$ denote the empirical mean and standard deviation of the entries of $\mathbf{L}$, and let $z_\ell = (L_\ell - \bar{L})/\sigma_{L}$. The $d=10$ features comprise:
\begin{enumerate}
    \item \emph{magnitude statistics}: mean, median, and minimum of $|\mathbf{L}|$, and the variance of $\mathbf{L}$.
    \item \emph{shape moments} of $\mathbf{L}$: empirical skewness $\mathbb{E}[z_\ell^{3}]$ and excess kurtosis $\mathbb{E}[z_\ell^{4}]-3$.
    \item \emph{normalized binary entropy} $\mathbb{E}[H_b(p_\ell)]$ of the normalized LLRs $p_\ell = \sigma(z_\ell)$, with $H_b$ the binary entropy and $\sigma(\cdot)$ the logistic function.
    \item \emph{polarity balance}: $2\bigl|\Pr(L_\ell > 0) - \tfrac{1}{2}\bigr|$, the LLR sign skew toward one polarity.
    \item \emph{sign transition rate}: the fraction of adjacent indices $\ell$ with \mbox{$\mathrm{sgn}(L_\ell)\neq\mathrm{sgn}(L_{\ell+1})$}.
    \item \emph{spectral mid-band energy}: the fraction of fast Fourier transform (FFT) magnitude energy of the per-block LLR vector in the central half of the spectrum.
\end{enumerate}

Across the experiments, the normalized binary entropy and the excess kurtosis best captured the distributional differences between channel states, and the classifier accordingly weights them most heavily in its decisions.

\subsubsection{Data regimes}
\label{subsubsec:data_regimes}
The experiments draw codewords from two channel-state distributions, used at different pipeline stages.

\paragraph*{Discrete state regime} Channel parameters are drawn from $\{\boldsymbol{\theta}_{\mathrm{good}},\boldsymbol{\theta}_{\mathrm{bad}}\}$ via an imbalanced coin toss with $\Pr(\mathrm{good})=p_{\mathrm{good}}=0.25$, shared across all discrete state experiments. The imbalance models a sparse communication regime in which the reliable state, where the heavy DL decoder pays off, is the uncommon event, and the receiver is expected to default to the lightweight decoder most of the time. This regime is used for: (i) training the classifier (and, upstream, the GNN of~\cite{nvidia_gnn_bp}), (ii) computing the Mondrian quantiles of Section~\ref{sec:background_and_preliminaries} on a held-out calibration draw, and (iii) test-time evaluation of classifier accuracy, per-class coverage, and mistake capture rate, which are only well defined when a state label exists.

\paragraph*{Continuous state regime} Channel parameters are drawn by linear interpolation,
\begin{equation}
    \boldsymbol{\theta}(u) = (1-u)\,\boldsymbol{\theta}_{\mathrm{good}} + u\,\boldsymbol{\theta}_{\mathrm{bad}},
    \label{eq:alpha_interp}
\end{equation}
where \mbox{$u\in[0,1]$} is the \textit{degradation level}, with \mbox{$u=0$} the good state and \mbox{$u=1$} the bad state, drawn as \mbox{$u\sim\mathrm{Uniform}(0,1)$} independently per codeword. Although each entry of $\boldsymbol{\theta}$ could follow its own interpolation, we adopt this single-parameter model as tractable and sufficiently challenging. The state $u$ is never observed by the receiver. This regime is used for the end-to-end evaluation reported in Section~\ref{subsec:agg_results}: BER, decoder cost, and routing fractions. Training and calibrating a classifier requires discrete classes, so both use the two states. Practical channels, however, are not partitioned into states but vary continuously between them, which the continuous-\mbox{$u$} draw reproduces. This gives the calibrate-on-discrete, test-on-continuum setting studied in Section~\mbox{\ref{subsec:dist_shift}}.

\subsubsection{Scenario parameters}
\label{subsubsec:scenario_params}
Each scenario pairs one channel with one impairment and two discrete calibration states, clean and burst. Quantization uses a $q=6$ bit quantizer with clipping level $c=4$ in the clean state and $c=3.25$ in the burst state, at $E_b/N_0=6$~dB in both. LLR mismatch applies a multiplicative dither of standard deviation $\sigma_\xi=0.25$ in the clean state and $\sigma_\xi=0.35$ in the burst state, at $E_b/N_0=6$~dB. CCI adds a burst QPSK interferer at power scale $\beta=0.20$, present only in the burst state, at $E_b/N_0=7$~dB in both, with the demapper using the true noise power. BG uses impulse rate $p=0.08$ in the clean state and $p=0.20$ in the burst state with $\kappa=15$, at $E_b/N_0=7$~dB in the clean state and $4$~dB in the burst state.

\subsection{Results}
\label{subsec:agg_results}

Table~\ref{tab:results} reports BER, the classifier and CP metrics, and the fraction of blocks routed to the GNN, across the four scenarios and the two routing policies of Section~\ref{subsec:policy}, at $\alpha=0.01$. All entries are for the \mbox{$N=2$} decoder pool of Section~\ref{subsec:setup}. We report two CP metrics.\label{subsec:binary_case} For \mbox{$N=2$}, protection and per-class coverage coincide, since a missed true class is exactly an unprotected error, so we report only per-class coverage, measured separately on each discrete state (rows ``coverage, good'' and ``coverage, bad''). The mistake-capture rate is the fraction of the classifier's mistakes that CP leaves ambiguous ($|\mathcal{C}_\alpha(\boldsymbol{\lambda})|>1$), handing them to the routing policy instead of a confident wrong decoder. Both metrics require a state label and are evaluated on the discrete-state regime of Section~\ref{subsubsec:data_regimes}.

\begin{table}[t]
\caption{Controlled-impairment results for the \mbox{$N=2$} decoder pool at $\alpha=0.01$. \mbox{``Perf'' = protect-performance}, \mbox{``Res'' = protect-resources}.}
\label{tab:results}
\centering
\footnotesize
\setlength{\tabcolsep}{4pt}
\renewcommand{\arraystretch}{1.15}
\resizebox{\columnwidth}{!}{%
\begin{tabular}{|l|c|c|c|c|}
\hline
                     & \textbf{Quant.} & \textbf{CCI} & \textbf{LLR Mism.} & \textbf{BG} \\
                     & (color)         & (AWGN)       & (color)            & (impulsive) \\
\hline
\multicolumn{5}{|l|}{\textit{Bit error rate}} \\
\hline
\quad BP-only        & $2.04{\times}10^{-3}$ & $7.4{\times}10^{-4}$ & $2.22{\times}10^{-3}$ & $4.98{\times}10^{-2}$ \\
\quad GNN-only       & $1.05{\times}10^{-3}$ & $1.5{\times}10^{-4}$ & $1.34{\times}10^{-3}$ & $3.29{\times}10^{-2}$ \\
\quad Routed, Perf & $1.05{\times}10^{-3}$ & $6.2{\times}10^{-4}$ & $1.56{\times}10^{-3}$ & $4.13{\times}10^{-2}$ \\
\quad Routed, Res  & $2.04{\times}10^{-3}$ & $6.4{\times}10^{-4}$ & $2.16{\times}10^{-3}$ & $4.60{\times}10^{-2}$ \\
\hline
\multicolumn{5}{|l|}{\textit{Classifier and conformal prediction (\%)}} \\
\hline
\quad Classifier accuracy & $27.7$ & $94.3$ & $75.6$ & $91.4$ \\
\quad Coverage, good      & $100$  & $98.6$ & $100$  & $97.7$ \\
\quad Coverage, bad       & $99.6$ & $98.2$ & $98.9$ & $99.1$ \\
\quad Mistake-capture     & $98.6$ & $54.5$ & $92.4$ & $72.1$ \\
\hline
\multicolumn{5}{|l|}{\textit{Blocks routed to GNN (\%)}} \\
\hline
\quad Protect-performance & $98$ & $55$ & $73$ & $56$ \\
\quad Protect-resources   & $0$  & $49$ & $9$  & $28$ \\
\hline
\end{tabular}%
}
\end{table}

\begin{figure}[t]
    \centering
    \includegraphics[trim=0 0 0 29bp, clip, width=\columnwidth]{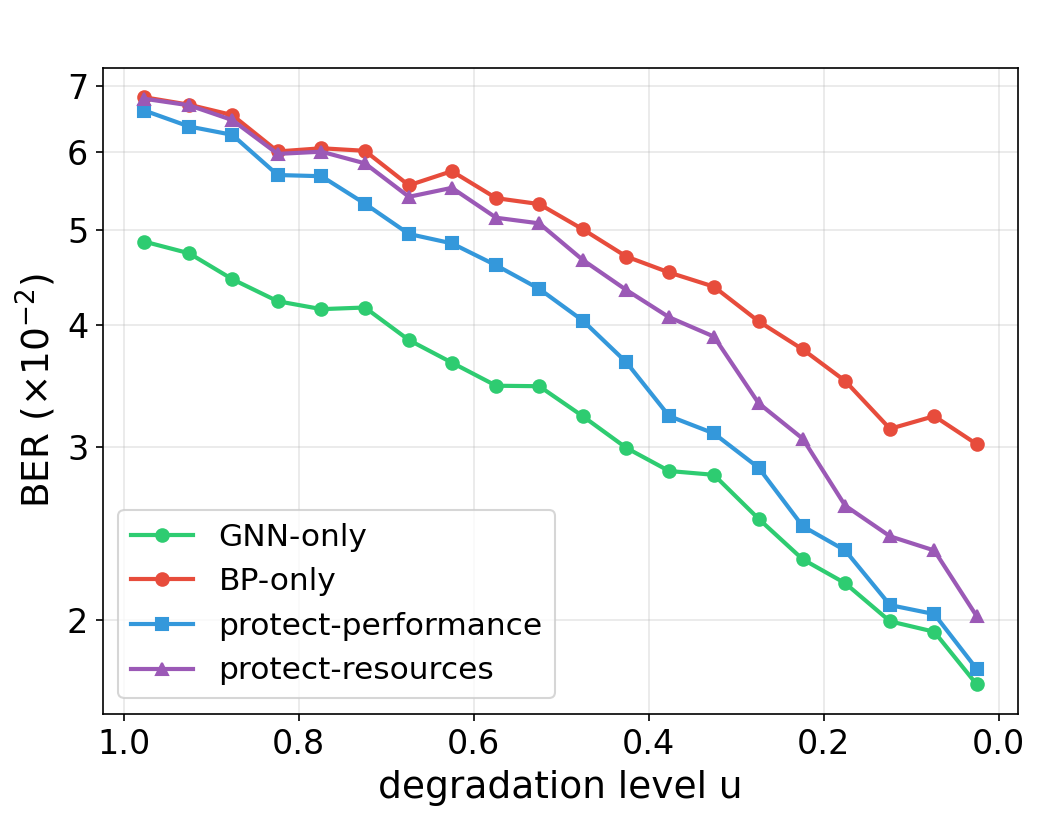}
    \caption{BG (impulsive) scenario: per-block BER binned along the degradation level $u$. GNN-only beats BP-only at every $u$, and both routing policies land between the two fixed decoders. The $u$-axis is reversed, with the burst regime ($u\!=\!1$) on the left and the clean regime ($u\!=\!0$) on the right.}
    \label{fig:bg_ber_vs_t}
\end{figure}

On performance, the routed BER lies between GNN-only and BP-only in every scenario (Table~\ref{tab:results}), with protect-performance closer to the GNN and protect-resources closer to BP. The GNN holds the lower BER of the two fixed decoders in all four scenarios, so routing never drops below it. Falling back to BP raises the BER only modestly, from $1.05\times10^{-3}$ to $2.04\times10^{-3}$ on quantization, from $1.34\times10^{-3}$ to $2.22\times10^{-3}$ on LLR mismatch, and from $3.29\times10^{-2}$ to $4.98\times10^{-2}$ on BG, so protect-resources trades a small error penalty for a large drop in decoder cost. Fig.~\ref{fig:bg_ber_vs_t} shows this ordering for the BG scenario, binning the per-block BER along the continuous state $u$: GNN-only lies below BP-only at every $u$, and both routing policies fall between them, protect-performance tracking GNN and protect-resources leaning toward BP.

On resources, the cost tradeoff spans three orders of magnitude. The GNN spends about $36\times10^{6}$ floating-point operations (FLOPs) per block against roughly $3\times10^{4}$ for BP, a factor near $1200$, while the router adds under $10^{3}$ FLOPs, about $3\%$ of a BP decode and already counted in the routed totals, a rather negligible overhead. A policy's aggregate cost is therefore set almost entirely by how often it still calls the GNN, which the final rows of Table~\ref{tab:results} report directly.

\subsection{The Contribution of Conformal Prediction as Classifier Accuracy Varies}
\label{subsec:cp_value}

CP helps in every scenario, but its contribution takes a different form in each, set by how accurate the classifier is. Under LLR mismatch the classifier is confident yet wrong on a share of blocks, at $75.6\%$ accuracy. CP catches many of these mistakes, holding per-class coverage near the $99\%$ target ($100\%/98.9\%$) and leaving $92.4\%$ of the errors ambiguous (mean size $1.40$). Under BG the classifier is fairly accurate, at $91.4\%$, yet CP still catches its mistakes, holding coverage at $97.7\%/99.1\%$ and keeping $72.1\%$ of them ambiguous for the routing policy. Under CCI the classifier is the most reliable, at $94.3\%$, so CP mainly adds a statistical guarantee to an already accurate classifier, catching $54.5\%$ of its few mistakes while coverage holds at $98.6\%/98.2\%$, and the mean set size stays very small at $1.06$, matching the classifier's confidence. In these three scenarios the two policies settle at two distinct performance-resource working points between the fixed decoders. Quantization is the exception. There the classifier collapses to $27.7\%$ accuracy, since coarse quantization erases the magnitude statistics it reads, and CP earns its place by holding to the routing policy while the classifier is confused, widening the prediction sets almost to the full label set (mean size $1.95$), holding per-class coverage at $100\%/99.6\%$, and capturing $98.6\%$ of the mistakes, so the two policies split to the extremes, $98\%$ of blocks to the GNN under protect-performance and $0\%$ under protect-resources. Taken together, these four scenarios show CP contributing in three ways of increasing strength. The smallest is attaching a statistical guarantee to an already accurate classifier, which is still useful. Stronger is falling back on the routing policy when the classifier is confused. Strongest is catching the classifier's mistakes when it is confidently wrong. In all four experiments, coverage holds despite the calibrate-on-discrete, test-on-continuum shift, a mild exchangeability violation we analyze in Section~\ref{sec:coverage_stress}.

\subsection{Generalization to \texorpdfstring{\mbox{$N=4$}}{N=4} Decoders}
\label{subsec:4state}

\begin{figure}[t]
    \centering
    \includegraphics[trim=0 0 0 18bp, clip, width=\columnwidth]{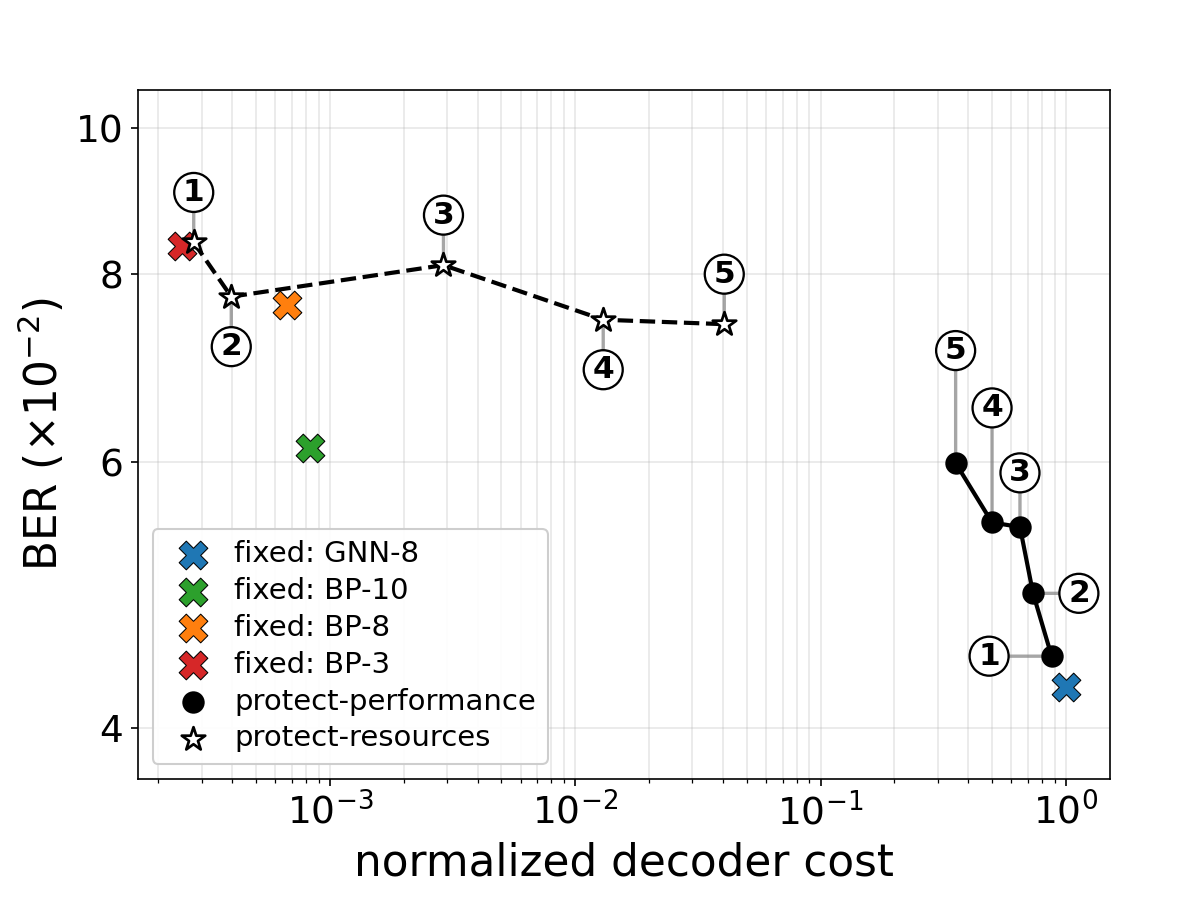}
    \caption{BER versus normalized decoder cost for the \mbox{$N=4$} pool, measured as FLOPs per block on log-log axes and normalized to GNN-8, the heaviest decoder in the pool. Fixed-decoder markers~($\times$) run one decoder on every block. Filled circles are protect-performance, open stars are protect-resources, and the numbered blob on each routed point indexes the swept $\alpha$: $1{=}0.001$, $2{=}0.005$, $3{=}0.01$, $4{=}0.05$, $5{=}0.1$.}
    \label{fig:resource_error}
\end{figure}

The framework extends naturally beyond two decoders. To validate this, we assemble a pool of four decoders: GNN-8 (the full learned decoder of Section~\ref{subsec:setup}) and three BP variants with $T_{\mathrm{BP}}=10$, $8$, and $3$ iterations (BP-10, BP-8, BP-3), spanning from a near-optimal decoder to a computationally ultralight decoder. The channel is the BG model of~\eqref{eq:bg}. The four states \mbox{$c_0$} to \mbox{$c_3$} are drawn at $u \in \{0, \tfrac{1}{3}, \tfrac{2}{3}, 1\}$ on the interpolation path~\eqref{eq:alpha_interp}, each a distinct channel parameter vector $\boldsymbol{\theta}$, here placing the impulse rate at $p \in \{0.10, 0.15, 0.20, 0.25\}$ with $\kappa=15$, from cleanest to most impulsive. State \mbox{$c_i$} is paired with the $i$-th decoder of the pool, so the most reliable channel is routed to the heaviest decoder and the noisiest to the lightest.
On top of the channel we apply a \textit{block-level multiplicative LLR mismatch}. Every LLR in a block is scaled by a single random factor $(1+\eta)$, with $\eta \sim \mathcal{N}(0, \sigma_\eta^2)$ drawn once per block and $\sigma_\eta=0.3$ shared across all four states. This is the block-level counterpart of the per-bit LLR mismatch of~\eqref{eq:llr_mismatch_alt}. Training and calibration follow the same procedure as Section~\ref{subsec:setup}.
At $\alpha=0.01$, protect-performance holds BER $=5.4\times10^{-2}$, close to GNN-8, at $0.65$ of the always-GNN-8 arithmetic cost, while protect-resources trades up to BER $=8.1\times10^{-2}$ for a cost of $2.9\times10^{-3}$ of GNN-8, within the lightweight-BP range. Per-class coverage is slightly below the $99\%$ target ($0.97$ to $0.98$), and CP leaves nearly every classifier mistake ambiguous, capturing $97\%$ to $99\%$ of them for the routing policy. Relative to the \mbox{$N=2$} case, the larger pool stretches the resource end of the tradeoff, since on a FLOP count BP-3 costs only $2.5\times10^{-4}$ of GNN-8, against $8.3\times10^{-4}$ for BP-10 and $6.7\times10^{-4}$ for BP-8. Fig.~\ref{fig:resource_error} shows the full tradeoff across the $\alpha$ sweep. The two policies trace clearly separated curves, with protect-performance near the GNN-8 operating point and protect-resources near BP-3. Coverage and mistake capture stay consistent across the sweep, which confirms that the framework, its guarantee, and the tradeoff between error rate and resources all scale to a larger decoder pool without any architectural change.

\subsection{From Prediction Sets to Routing Decisions}
\label{subsec:cp_role}

The way $\alpha$ gates routing, established in Section~\ref{sec:background_and_preliminaries}, generalizes to larger decoder pools, as illustrated in Fig.~\ref{fig:resource_error} for the \mbox{$N=4$} extension.

\begin{figure}[t]
    \centering
    \includegraphics[width=\columnwidth]{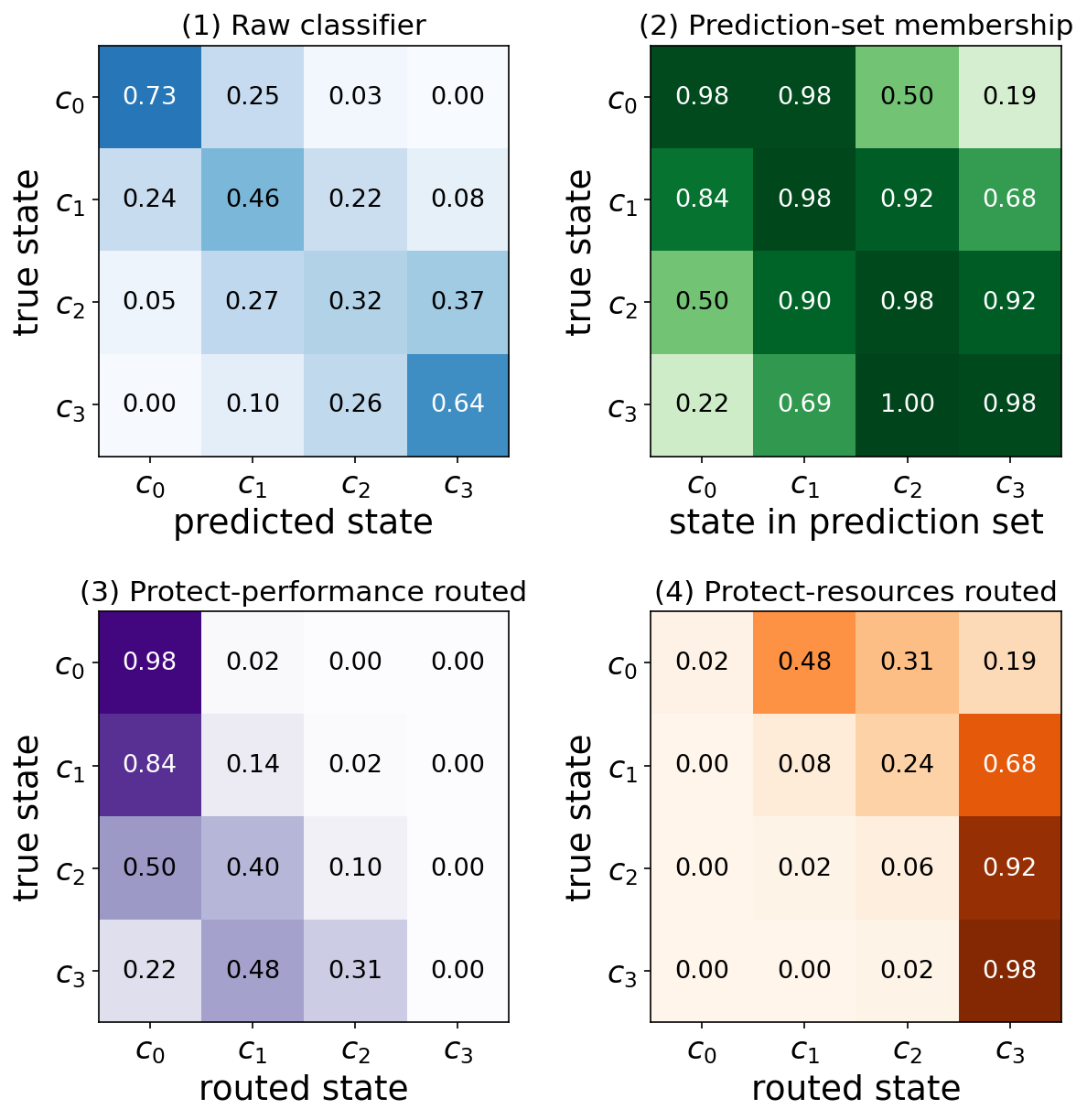}
    \caption{Confusion matrices for the \mbox{$N=4$} pool at $\alpha=0.01$, on the four discrete states. Panel (1): raw classifier decisions. Panel (2): prediction-set membership, the fraction of blocks of each true state whose set contains a given state. Panels (3) and (4): the decoder actually selected under protect-performance and protect-resources. Rows are true states, columns are the predicted, set-member, or selected states.}
    \label{fig:confusion_4state}
\end{figure}

Fig.~\ref{fig:confusion_4state} illustrates CP behavior on the \mbox{$N=4$} pool at the single operating point $\alpha=0.01$. The raw classifier (top-left panel) reaches $53\%$ accuracy overall, and its errors concentrate in the middle of the state range. The clean state \mbox{$c_0$} and the most impulsive state \mbox{$c_3$} are read most reliably ($0.73$ and $0.64$), whereas the intermediate states are the hardest ($0.46$ for \mbox{$c_1$} and $0.32$ for \mbox{$c_2$}), because these neighboring states overlap in feature space. Despite this, per-class coverage is slightly below the target on every state ($\approx0.98$), so the true state is almost always inside the prediction set. The two policies then read that set from opposite ends. Protect-performance (bottom-left) routes ambiguous blocks toward \mbox{$c_0$}, i.e., the heavy GNN-8 decoder, which protects the error rate. Protect-resources (bottom-right) routes them toward \mbox{$c_3$}, i.e., the lightweight BP-3 decoder, which protects resources. The prediction sets (top-right) are wide on the confusable states, with mean size $2.6$ on \mbox{$c_0$}, rising to $3.4$ and $3.3$ on \mbox{$c_1$} and \mbox{$c_2$}, and $2.9$ on \mbox{$c_3$}.

In the \mbox{$N=4$} setting, the two reliability notions of Section~\ref{subsec:binary_case} become distinguishable. Per-class coverage guarantees that the true state lies in the prediction set, whereas protection guarantees that the routed decoder is accurate enough under protect-performance ($P_{\hat{i}}\le P_{i^*}$) or light enough under protect-resources ($R_{\hat{i}}\le R_{i^*}$) for the true state. A wide non-singleton set can thus still route correctly and protect the block. Even without a distribution shift, per-class coverage and protection take different values, with coverage below the $1-\alpha$ target ($0.985$) and protection above it ($0.993$). Section~\ref{subsec:dist_shift} shows the same separation under a distribution shift.

\section{Multi-Carrier OFDM Experiments}
\label{sec:ofdm}
After validating the basic operation of our method, in this section we embed the framework in a full coded-OFDM receiver over standardized 3GPP fading channels, and test whether it remains robust across this realistic setting and different communication protocols. This multi-carrier setting is also larger in scale than the single-carrier experiments: it carries 5G NR LDPC codewords of length \mbox{$n=1000$} and \mbox{$n=2000$} on a full OFDM grid, and it uses a standardized link-level simulator in place of impairments injected one at a time on a single carrier. We assess this through the operating points reached, the contribution of CP to the routing, and the resulting protection rate. In \mbox{Section~\ref{sec:coverage_stress}} we examine two exchangeability violations that this deployment may bring.

\subsection{Channel and System Model}
\label{subsec:ofdm_scene}

We transmit QPSK symbols on an OFDM grid of \mbox{$N_{\mathrm{sc}}=324$} data subcarriers (\mbox{$N_{\mathrm{FFT}}=1024$}, subcarrier spacing \mbox{$\Delta f = 30$~kHz}, carrier \mbox{$f_c = 2.6$~GHz}, mobile speed $3$~m/s), carrying one LDPC codeword per OFDM symbol.
Two 5G NR LDPC codes are evaluated, both of rate $1/2$, \mbox{$(n,k)=(1000,500)$} and \mbox{$(2000,1000)$}, decoded by BP at a fixed \mbox{$E_b/N_0=3$~dB}. Unlike the single-carrier case of Section~\ref{sec:Experiments_and_Results}, the OFDM receiver restores the non-trivial $\mathbf{H}$ of~\eqref{eq:general_channel}, a per-subcarrier multiplication by a diagonal $\mathbf{H}$ in the frequency domain. With perfect CSI, the receiver applies zero-forcing equalization, dividing each subcarrier by its channel gain, before computing per-subcarrier LLRs. Equalization is therefore idealized, and only the decoder is kept blind to the true $E_b/N_0$, which confines the impairment to the decoding stage and induces the LLR mismatch. A blind-equalization variant is left to future work.

Propagation follows the 3GPP TR~38.901 tapped delay line (TDL) model~\cite{3gpp_38901}, simulated with the Sionna link-level library~\cite{sionna}. As in the impairment sweep $\boldsymbol{\theta}(u)$ of~\eqref{eq:alpha_interp}, a single scalar parameter determines the channel state, in between two calibrated states. Here that scalar is a morphing variable $v\in[0,1]$ that changes a common TDL-E profile between two endpoints:
The good endpoint ($v=0$) is a strong line-of-sight (LOS) channel, with an LOS power fraction of $0.80$ (the share of received power carried by the direct path), a Rician factor \mbox{$K\approx19$~dB}, and a long \mbox{$1000$~ns} RMS delay spread, making it highly frequency-selective. The bad endpoint ($v=1$) is a non-line-of-sight (NLOS) Rayleigh channel (\mbox{$K\to-\infty$}) with a short \mbox{$30$~ns} RMS delay spread, making it nearly frequency-flat. Increasing $v$ lowers the LOS fraction linearly and shortens the delay spread log-linearly, so the endpoints are not a single linear interpolation, and we keep $v$ distinct from the channel state $u$ defined in~\eqref{eq:alpha_interp}.

The decoder pool is a BP iteration ladder. The light decoder \mbox{$D_1$} is a BP decoder with \mbox{$T_{\mathrm{BP}}=10$} iterations (BP-10), and the heavy decoder \mbox{$D_2$} uses \mbox{$T_{\mathrm{BP}}=40$} (BP-40), chosen because further increasing the number of iterations does not improve the error rate. The GNN decoder is left out of the pool, since its error rate on these longer 5G NR codes was worse than both BP settings.

\subsection{Calibration and Test Protocol}
\label{subsec:ofdm_protocol}

The classifier and CP layer are trained and calibrated on three discrete channel states, good, bad, and an intermediate mid state ($v=0.15$, \mbox{$K\approx16$~dB}) added to populate the transition region, using i.i.d.\ draws per state. At test time the channel is instead swept over the full continuum $v\sim\mathcal{U}[0,1]$, drawn independently per block, so the channel realization does not coincide with a calibrated state (with probability $1$). Since there are three distinct channel states in training yet only two decoders, the mapping from channels to decoders depends on the chosen policy. Moreover, with three channels the protection rate and per-class coverage do not coincide as they did in the binary case of Section~\ref{subsec:binary_case}. The two conformal policies of Section~\ref{sec:method} specialize accordingly. BP-40 pays off on the good and mid channels but is inefficient on bad, so protect-performance routes to BP-40 unless the prediction set is exactly $\{\text{bad}\}$, whereas protect-resources routes to BP-10 by default and to BP-40 only when the set excludes bad. Both policies are asymmetric, unlike the binary-case policies, which mirror each other across the two singletons.

\subsection{Performance--Resource Operating Point}
\label{subsec:ofdm_pareto}
As in Section~\ref{subsec:setup}, we measure decoder cost by FLOPs per block. Because both decoders run BP on the same fixed parity-check graph and differ only in iteration count, this cost is roughly proportional to that count, so BP-10 costs $0.25$ of BP-40. In absolute terms BP-40 uses about \mbox{$1.18\times10^{6}$} operations per block for \mbox{$n=1000$} and \mbox{$2.19\times10^{6}$} for \mbox{$n=2000$}. The classifier runs on every block and adds about \mbox{$1.3\%$} of the BP-40 cost. The feature extractor, classifier, and Mondrian CP layer are unchanged from Section~\ref{sec:method}.

The classifier reaches only $62\%$ accuracy ($n=1000$) and $66\%$ ($n=2000$), and on its own it routes $44\%$ ($n=1000$) and $38\%$ ($n=2000$) of bad-state blocks to the costly BP-40. The routing method bounds this exposure by $\alpha$, maintaining \mbox{$\rho_R,\rho_P\ge1-\alpha$} on both policies across the sweep (the one exception is \mbox{$\rho_P=0.978$} at \mbox{$\alpha=0.01$}), so each block reaches the decoder favored under the user's chosen $\alpha$ and policy.

\begin{figure}[t]
    \centering
    \includegraphics[trim=0 0 0 42bp, clip, width=\columnwidth]{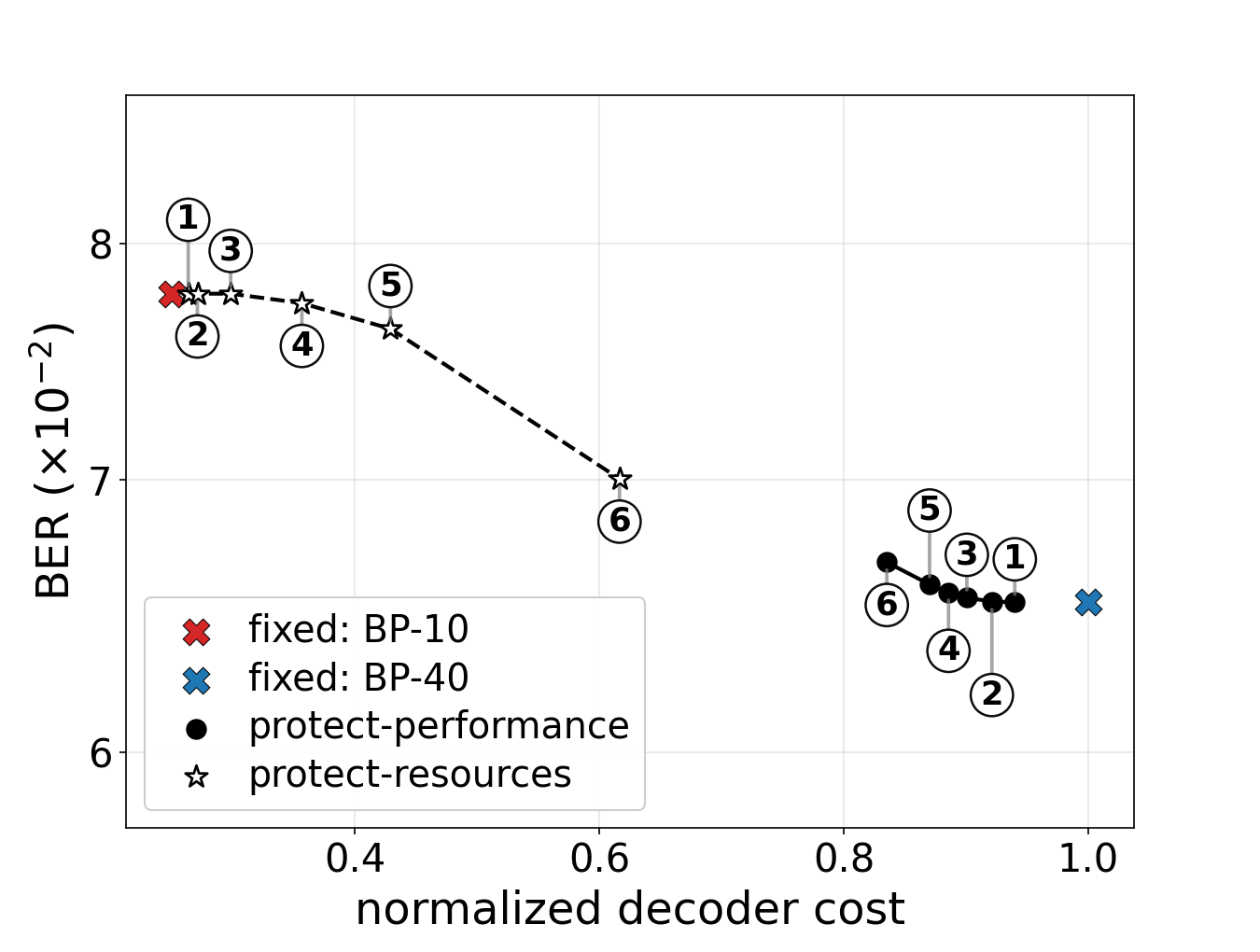}
    \caption{Performance-resource tradeoff for the continuous-fading test ($n=1000$), under the asymmetric protect-resources policy of Section~\ref{subsec:ofdm_pareto} (route to BP-40 whenever the prediction set excludes bad). Coded BER versus normalized decoder cost, measured as FLOPs per block with BP-40 $=1$, as $\alpha$ sweeps the grid. Protect-resources traces the full curve from the BP-10 corner as $\alpha$ grows. Numbered markers index the swept $\alpha$ values, $1=0.01$, $2=0.05$, $3=0.1$, $4=0.15$, $5=0.2$, $6=0.3$.}
    \label{fig:ofdm_pareto}
\end{figure}

Fig.~\ref{fig:ofdm_pareto} plots BER against normalized decoder cost as $\alpha$ sweeps the grid, with the two fixed decoders marking its endpoints. Protect-performance matches the BER of BP-40 to within $0.3\%$ while using about $10\%$ less computation ($\alpha=0.10$, $n=1000$). Protect-resources instead keeps the cost near that of BP-10 at small $\alpha$ and raises it toward BP-40 as $\alpha$ grows.

\subsection{Conformal Coverage Under Realistic Violations}
\label{sec:coverage_stress}

We now test the conformal layer's coverage guarantee in the same OFDM setting, as this deployment can break the exchangeability premise in two ways. The channel may carry temporal memory across blocks, so consecutive codewords become correlated rather than independent. A second source of non-exchangeability is that calibration uses discrete states while the test channel varies continuously, so a test block rarely matches any calibrated state. We examine the two violations in turn. Under temporal memory we also ablate the per-class Mondrian construction against a single pooled (marginal) threshold.

\subsubsection{Conditioning Under Temporal Memory}
\label{subsec:ge_conditioning}

We keep the two discrete channel states, good and bad, and the two BP decoders of Section~\ref{subsec:ofdm_scene}. However, we assume in this subsection that consecutive codewords are now coupled by a two-state Gilbert-Elliott Markov chain~\cite{gilbert1960,elliott1963}, so the state persists across blocks instead of being drawn independently for each block, with the state re-evaluated for a transition only once every \mbox{$T_{\mathrm{markov}}=8$} consecutive codewords. The classifier and CP quantiles are calibrated, as before, on i.i.d.\ draws of the two channels. The two channels are unchanged, so their per-state BER and resource cost carry over from Section~\ref{subsec:ofdm_pareto}. With only two states, protection rate and per-class coverage coincide (Section~\ref{subsec:binary_case}), so coverage alone captures the guarantee.

This experiment also ablates the necessity of Mondrian's per-class quantile against the single pooled quantile of marginal CP. Marginal CP uses one threshold pooled over both states, so it can only control the error rate averaged over the two states. Because the good (LOS) and bad (NLOS) endpoints have very different score distributions, that single threshold over-covers the good state and under-covers the bad at every tested level $\alpha\in\{0.01,0.05,0.10,0.15,0.20,0.30\}$. At $\alpha=0.10$ (target $0.90$) coverage reaches $0.98$ on good but $0.81$ on bad, with $0.96/0.84$ for $n=2000$, so marginal CP violates the per-class guarantee. Mondrian CP, a standard remedy when classes carry different score distributions~\cite{CP_Outliers}, restores the class-conditional guarantee~\eqref{eq:mondrian_coverage}, holding both states on the $1-\alpha$ target across the same sweep (\mbox{$0.90/0.90$} at \mbox{$\alpha=0.10$}, \mbox{$0.89/0.90$} for \mbox{$n=2000$}). Its mean set size stays close to the marginal one but changes more gradually with \mbox{$\alpha$} (\mbox{$1.68$} to \mbox{$0.83$} against \mbox{$1.75$} to \mbox{$0.83$} for \mbox{$n=1000$}). These results indicate that per-class coverage holds under the temporal memory as well. We connect this to the per-block routing operation, as the router evaluates each block's state on its own, with no dependence on neighboring blocks, so the state ordering does not affect within-class exchangeability.

\subsubsection{Coverage Under Calibration--Test Distribution Shift}
\label{subsec:dist_shift}

We now return to the operating-point test of Section~\ref{subsec:ofdm_pareto}, where the classifier is calibrated on three discrete channel-states but tested on $v\sim\mathcal{U}[0,1]$. This continuous out-of-distribution shift~\cite{covariate_shift} can break within-class exchangeability. To measure how far this degrades the guarantee, we calibrate on the three discrete states, test on the continuum, and compare the empirical per-class coverage and the protection rates $\rho_P$ and $\rho_R$ against the $1-\alpha$ target across the $\alpha$ grid.

\begin{figure}[t]
    \centering
    \includegraphics[width=\columnwidth]{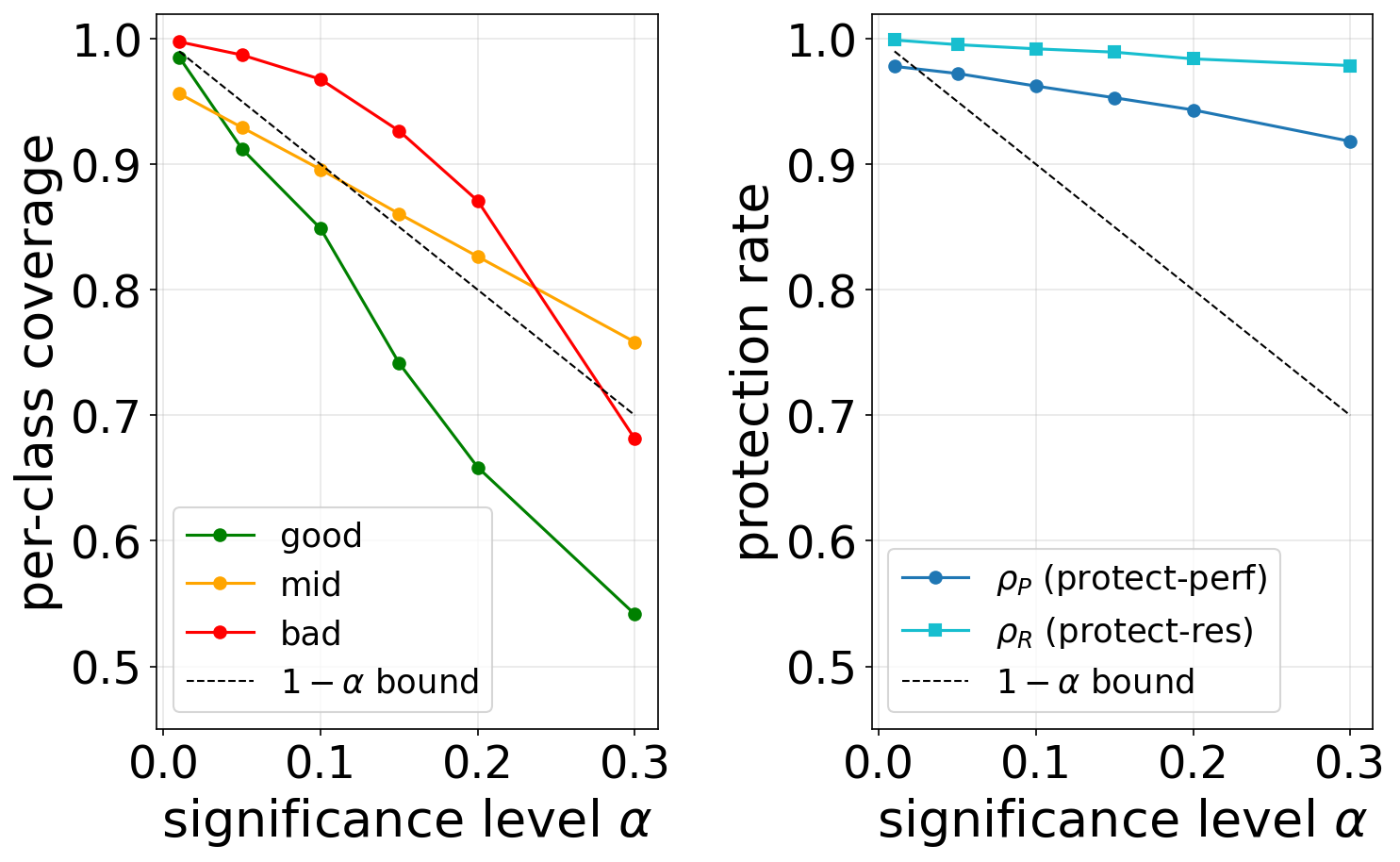}
    \caption[Coverage and protection under the calibrate-on-discrete, test-on-continuum shift.]{Coverage and protection under the calibrate-on-discrete, test-on-continuum shift (\mbox{$n=1000$}). Left: per-class coverage against the \mbox{$1-\alpha$} target. The good class falls below the target, increasingly as \mbox{$\alpha$} grows, the bad class stays above it until \mbox{$\alpha=0.3$}, and the mid class stays within \mbox{$0.06$} of it. Right: both protection rates. \mbox{$\rho_P$} and \mbox{$\rho_R$} stay above the \mbox{$1-\alpha$} bound, except \mbox{$\rho_P$} at \mbox{$\alpha=0.01$} (\mbox{$0.978$}).}
    \label{fig:dist_shift_metrics}
\end{figure}

As Fig.~\ref{fig:dist_shift_metrics} shows, the protection rate is robust to the shift while per-class coverage is not. Protection meets its \mbox{$1-\alpha$} target as discussed in Section~\ref{subsec:ofdm_pareto}, brought here again for comparison with coverage. Coverage, by contrast, falls below target on the good class, reaching only \mbox{$0.85$} (\mbox{$n=1000$}) and \mbox{$0.77$} (\mbox{$n=2000$}) at \mbox{$\alpha=0.10$}, while the mid and bad channels stay close to or above the nominal \mbox{$0.90$} (\mbox{$0.90/0.97$} and \mbox{$0.87/0.97$}).

This resilience follows from the policies, as a block that loses good-class coverage is still routed to BP-40 unless the prediction set collapses to a confident singleton.

Across both realistic-violation tests, the routing decision stays protected even where per-class coverage does not: temporal memory is benign once the router acts per state, and protection is preserved through the calibrate-on-discrete, test-on-continuum shift that degrades good-class coverage.

% ------------------
% --- Conclusion ---
% ------------------
\section{Conclusion}

We introduced an uncertainty-aware framework that selects a decoder from a candidate pool through conformal decoder routing, blind to both the LLR distribution and the channel state. Across synthetic impairments, a four-decoder pool, and a coded-OFDM system with Gilbert-Elliott memory, each policy reached its intended working point and coverage held under temporal memory. The framework wraps any existing pool of decoders. The tradeoffs involved in the decoder operation pervade the various parts of communication systems, from coding and modulation to higher-layer protocols, both at design time and during inference. Wherever such tradeoffs arise, a similar CP and router design could control them under protection and coverage guarantees, all through a single parameter.

\FloatBarrier

\balance  % balance the final two columns of the bibliography

% --- References ---
\bibliographystyle{IEEEtran}
\bibliography{references}

\end{document}